\RequirePackage[T1]{fontenc}
\documentclass[journal,10pt,letterpaper]{IEEEtran}

\usepackage{amsmath,amssymb,graphicx,array,booktabs,cite,url}
\usepackage[hidelinks,bookmarksdepth=2]{hyperref}
\IEEEsetheadermargin{t}{0.55in}
\hypersetup{pdftitle={PhantomRF-Cardio: A Physics-Based Framework for Dynamic Cardiac Digital Phantom Modeling and Synchronized RF Data Generation},pdfauthor={Xiaoying Zheng, Yuan Qi, Jipeng Xu, Yuanqing Yang, Xingqi Xuan, Yulin Zhou, Shilie Zheng, Xiaonan Hui, Xianmin Zhang}}
\begin{document}
\title{PhantomRF-Cardio: A Physics-Based Framework for Dynamic Cardiac Digital Phantom Modeling and Synchronized RF Data Generation}
\author{Xiaoying~Zheng,~\IEEEmembership{Graduate Student Member,~IEEE},
Yuan~Qi,~\IEEEmembership{Graduate Student Member,~IEEE},
Jipeng~Xu,~\IEEEmembership{Graduate Student Member,~IEEE},
Yuanqing~Yang,~\IEEEmembership{Graduate Student Member,~IEEE},
Xingqi~Xuan,~\IEEEmembership{Member,~IEEE},
Yulin~Zhou,~\IEEEmembership{Member,~IEEE},
Shilie~Zheng,~\IEEEmembership{Member,~IEEE},
Xiaonan~Hui,~\IEEEmembership{Member,~IEEE},
and Xianmin~Zhang,~\IEEEmembership{Member,~IEEE}%
\thanks{This work was supported by the National Natural Science Foundation of China (Grant 62371419), the National Natural Science Fund for Excellent Young Scientists Fund Program (Overseas), the Zhejiang Provincial Leading Innovation and Entrepreneurship Team Program---Young Scientist Innovation Team (Grant 2025R01003) and the Ningbo Natural Science Foundation (Grant 2024H008). The authors gratefully acknowledge the support of Zhejiang University Education Foundation Qizhen Scholar Foundation.}%
\thanks{The authors are with the College of Information Science and Electronic Engineering, Zhejiang University, Hangzhou, Zhejiang 310027, China.}%
\thanks{\emph{(Corresponding author: Xiaonan Hui, e-mail: x.hui@zju.edu.cn)}}}
\maketitle
\begin{abstract}
Evaluating radio-frequency (RF) imaging of cardiac motion requires time-resolved spatial references synchronized with RF measurements, which are difficult to acquire in vivo. Moreover, whole-heart contours cannot adequately capture local changes in tissue composition during cardiac contraction. This paper presents PhantomRF-Cardio, a physics-based framework for dynamic digital phantom modeling and synchronized RF data generation. Subject-specific thoracic phantoms are constructed from computed tomography (CT) scans by incorporating tissue-specific dielectric properties and adapting cardiac and respiratory motion priors. Full-wave electromagnetic responses and regional tissue volume fractions computed at 45 discrete cardiopulmonary states are jointly interpolated along a shared trajectory derived from electrocardiograms and respiratory recordings, enabling synchronized RF and 3-D tissue data generation across physiological rhythms without additional full-wave simulations. A voxelwise representation based on the sum of absolute changes in regional tissue fractions preserves local tissue variations that would otherwise cancel in whole-heart occupancy maps. Using 290 CT scans and physiological recordings from 60 donors, the framework generated 1,740 paired 30-s windows. Evaluation on 870 held-out state pairs yielded median relative interpolation errors of 0.0312\%, 1.77\%, 1.48\%, and 2.72\% for the full RF response, contraction-induced difference, regional tissue fractions, and their signed changes, respectively. The framework provides synchronized RF data and voxelwise cardiac tissue references for developing and quantitatively evaluating time-resolved 3-D RF cardiac imaging methods.
\end{abstract}

\section{Introduction}\label{sec:introduction}

\IEEEPARstart{N}{oncontact} cardiac monitoring with radio-frequency (RF) signals relies on variations in electromagnetic responses induced by the motion of the heart and surrounding tissues. One approach to exploiting these motion-induced variations is near-field coherent sensing (NCS), which recovers cardiac and respiratory rhythms from tissue-motion-induced modulation of RF signals~\cite{Hui2018NCS}. Simple transceiver circuits enable compact, low-cost wireless sensors for noninvasive bedside monitoring~\cite{Sharma2020Wearable}. Extending such sensing systems to multichannel spatial observations, however, requires accommodating multiple antennas within a limited area of the chest. At 1\,GHz, the free-space wavelength is approximately 30\,cm, limiting the number of conventional antennas that can be accommodated over the heart. Electromagnetic coupling with biological tissues enables the use of smaller antennas and concentrates RF energy within the target region. In a controlled comparison, power flow in tissue was 13.2\,dB higher with near-field coupling than with far-field excitation~\cite{Li2024Coupling}. Arrays of such sensors enable multichannel acquisition of cardiac signals at different locations on the chest~\cite{Li2024Multipoint}, providing a basis for extending physiological monitoring to spatially resolved cardiac imaging. Evaluating such imaging methods requires RF observations paired with synchronized, time-resolved spatial references that characterize internal cardiac tissue variations.

\begin{figure*}[!t]
\centering
\includegraphics[width=0.86\linewidth]{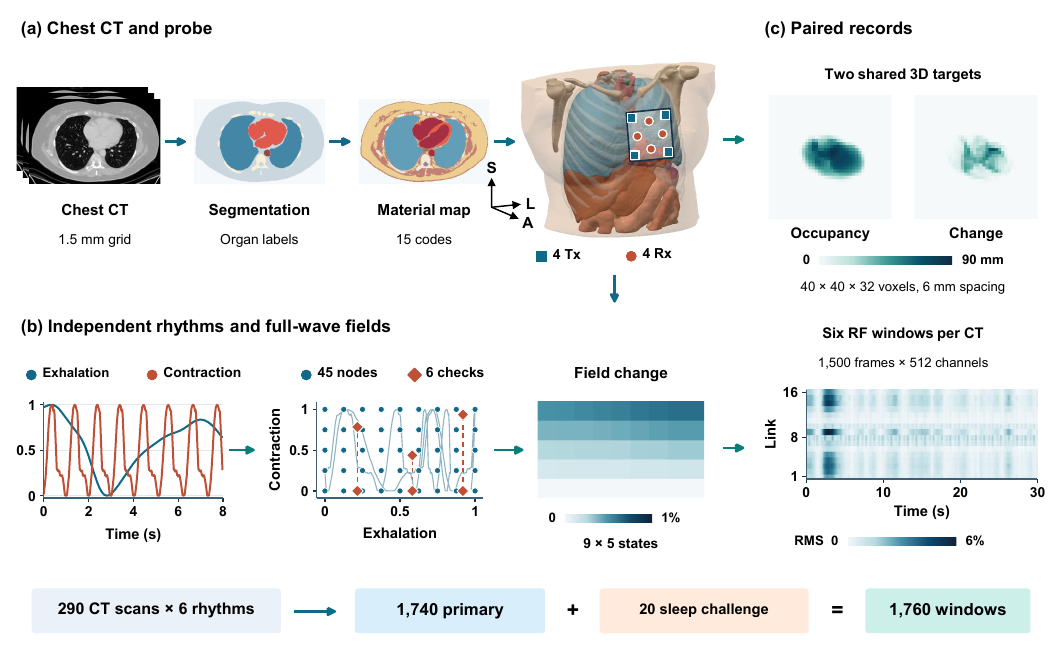}
\caption{Generation of paired RF data from chest CT. (a) Multi-organ phantom and probe. L, S, and A denote left, superior, and anterior, respectively. (b) Physiological rhythms and the cardiopulmonary state grid. (c) Three-dimensional target maps and dynamic RF sequences.}
\label{fig:workflow}
\end{figure*}

Existing RF-based cardiac monitoring studies primarily focus on temporal physiological information. RF signals have been used to monitor heart rate variability over extended periods~\cite{Zhang2024RFCardiac}, while publicly available radar datasets with simultaneous electrocardiographic recordings provide temporal references for individual heartbeats~\cite{Lei2024FMCWDataset}. However, these physiological references do not characterize the spatial distribution of cardiac tissue variations associated with RF observations. Changes in lung air content during respiration also affect microwave scattering within the thorax~\cite{Gaikovich2023Thorax}. Generating RF data with synchronized spatial references therefore requires accounting for both cardiac and respiratory motion and the associated variations in heterogeneous tissue distributions.

Helical computed tomography (CT) can image the entire thorax in a single breath hold~\cite{Tello1995Thorax}. Segmenting the heart, lungs, and chest wall in the same volume preserves their relative positions in three dimensions~\cite{Wasserthal2023}, providing the anatomical basis for modeling tissue distributions along RF propagation paths. Routine chest CT, however, generally captures a single anatomical configuration. The Visible Human Project provides detailed tissue boundaries from CT scans, magnetic resonance images, and cryosections of cadavers~\cite{Ackerman1998VHP,Noetscher2017VHP}, but these static data cannot characterize cardiac motion in vivo. Cine magnetic resonance imaging (MRI) resolves ventricular and myocardial geometric variations throughout the cardiac cycle~\cite{Bernard2018ACDC}. Radar signals have also been used for respiratory gating in MRI~\cite{Lee2025RadarMRI} and for sorting four-dimensional CT images by respiratory and cardiac phase~\cite{Zhu2025Radar4DCT}. Although physiological phase information facilitates temporal alignment, voxelwise comparisons still require spatial registration to the RF probe and correction for differences in posture and respiratory state between separate acquisitions. Synchronized 3-D tissue references for RF observations therefore remain difficult to obtain.

Digital phantoms offer an alternative by explicitly defining anatomical geometry, tissue properties, and physiological motion before electromagnetic simulation, allowing RF responses and spatial references to be derived from the same anatomical state. Cardiac and respiratory motion are parameterized in the four-dimensional XCAT phantom~\cite{Segars2010XCAT}. Dynamic MR images synthesized from a finite element heart model have also been used to validate regional myocardial strain measurements~\cite{Mukherjee2024InSilico}. In simulations of a cardiopulmonary model, microwave coincident imaging resolved the cardiac outline~\cite{Li2025MCI}. Cardiac Mesh-SAR pairs simulated observations with whole-heart or biventricular meshes~\cite{Li2026SAR2Mesh}. However, repeated full-wave simulations are computationally demanding when generating extended RF sequences across different physiological rhythms. Moreover, whole-heart contours cannot fully characterize internal tissue variations. During ventricular contraction, for example, myocardium can replace blood within a voxel that remains inside the heart throughout contraction. These challenges motivate a data generation framework that combines dynamic electromagnetic modeling, efficient temporal synthesis, and tissue-resolved spatial references.

To address these challenges, we propose PhantomRF-Cardio, a physics-based framework for dynamic cardiac digital phantom modeling and synchronized RF data generation. CT-derived thoracic phantoms integrate tissue-specific dielectric properties with cardiac and respiratory motion priors, while state-space interpolation enables synchronized generation of multichannel RF responses and 3-D cardiac tissue maps across physiological rhythms. Using 290 CT scans, the framework generated 1,740 primary paired windows and 20 supplementary sleep-challenge windows. Interpolation accuracy was assessed against held-out full-wave solutions, and data applicability to RF cardiac imaging was demonstrated using two additional clinical CT-derived models.

The main contributions are as follows:
\begin{enumerate}
\item \textbf{Subject-specific dynamic cardiac digital phantom modeling.} CT-derived organ geometry constrains population-based cardiac and respiratory motion priors to construct heterogeneous thoracic phantoms, capturing motion-induced variations in tissue distributions, spatial dielectric properties, and RF responses.
\item \textbf{State-space-based synchronized RF data generation.} Full-wave solutions at 45 discrete cardiopulmonary states are reused through interpolation along shared physiological trajectories, synchronizing RF responses and regional tissue fractions across rhythms. We quantify interpolation errors for the full RF response and the substantially weaker contraction-induced component.
\item \textbf{Voxelwise cardiac tissue reference generation.} Voxelwise summation of absolute changes in regional tissue fractions preserves local exchanges between myocardium and blood that can cancel in whole-heart occupancy maps, providing spatial references synchronized with RF responses.
\end{enumerate}
\section{Dynamic Cardiac Digital Phantom and Electromagnetic Modeling}\label{sec:phantom}

\subsection{CT-Based Anatomical Modeling and Probe Geometry}\label{sec:anatomy}

\begin{figure}[!t]
\centering
\includegraphics[width=0.72\linewidth]{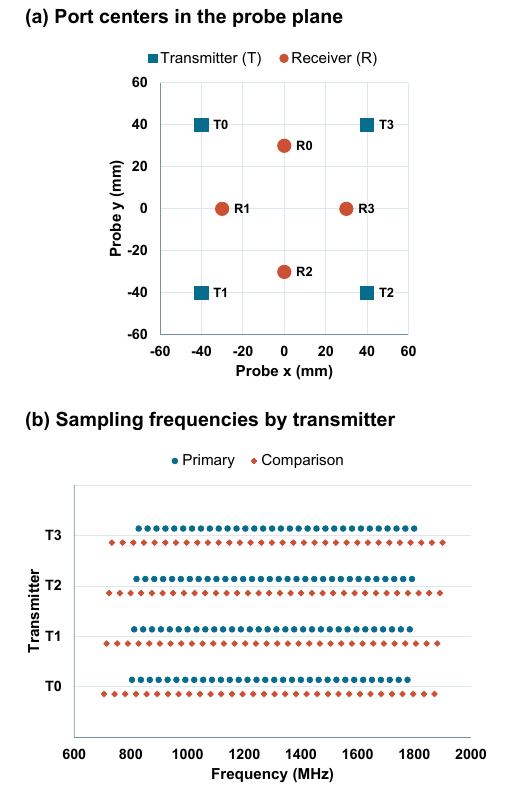}
\caption{RF array and frequency sampling. (a) Transmit and receive ports in the probe plane. (b) Interleaved frequencies under the primary and~\mbox{comparison schemes.}}
\label{fig:ports}
\end{figure}

For each CT scan, a subject-specific thoracic phantom was constructed by resampling the CT volume on an isotropic 1.5-mm grid. The multiorgan anatomy in Fig.~\ref{fig:workflow}(a) preserves the relative spatial relationships among the heart, lungs, chest wall, and surrounding tissues, defining the tissue distributions along RF propagation paths. Using the sternum as an anatomical landmark, a rigid array of four transmitters and four receivers was positioned against the anterior chest wall. The port layout in Fig.~\ref{fig:ports}(a) and the probe pose remained fixed across all cardiopulmonary states of each phantom. The resulting anatomical model and probe configuration establish a common spatial reference for dynamic tissue modeling and electromagnetic simulations. At each cardiopulmonary state, tissue deformation determines both the heterogeneous material distribution for full-wave simulation and the voxelwise volume fractions of the myocardium and four cardiac chambers. These state-dependent quantities form the basis for generating synchronized RF sequences and spatial references along physiological trajectories derived from the recordings in Fig.~\ref{fig:workflow}(b), as illustrated in Fig.~\ref{fig:workflow}(c).

\subsection{Subject-Specific Cardiopulmonary Motion Modeling}\label{sec:motion}

Let $\mathbf{x}$ denote a tissue location in the reference anatomical frame, whose positive axes follow the L, S, and A directions in Fig.~\ref{fig:workflow}(a). Cardiac and respiratory motion are parameterized by a cardiopulmonary state $\mathbf{s} = (e,b)$, and the corresponding tissue position in the probe frame is given by

\begin{equation}\label{eq:pose}
\mathbf r_{\mathbf s}(\mathbf x)=\mathbf R\bigl[\mathbf x+\mathbf u(\mathbf x;\mathbf s)\bigr]+\mathbf a.
\end{equation}
Here, $e,b \in [0,1]$ denote the normalized exhalation and contraction coordinates, respectively, and $\mathbf{u}(\mathbf{x};\mathbf{s})$ represents the 3-D displacement from the reference location. The rotation $\mathbf{R}$ and translation $\mathbf{a}$ map anatomical coordinates to the probe frame, whose in-plane axes are shown in Fig.~\ref{fig:ports}(a).

Population motion priors were derived from cine cardiac MRI~\cite{Bernard2018ACDC} and pulmonary landmark displacements over the respiratory cycle~\cite{Vandemeulebroucke2011Motion}. To adapt cardiac motion to individual anatomy, the cardiac long axis was defined from the left atrial centroid to the left ventricular centroid, orienting longitudinal shortening and torsion. Radial contraction was modeled about each ventricular centroid, while the segmented chamber volumes set the targets for ventricular emptying and atrial filling. The contraction coordinate $b$ represents the degree of contraction in the model rather than the ejection fraction.

For respiratory motion, lung dimensions were estimated from the 5th and 95th percentiles of lung voxel coordinates along each axis. The respiratory prior was scaled to these dimensions, and a tetrahedral displacement model coupled lung motion to the chest wall and surrounding tissues. The resulting cardiopulmonary deformation defines state-dependent tissue distributions in the probe frame. The volume fraction of cardiac region $c$ within target voxel $v$ is defined as

\begin{equation}\label{eq:fraction}
F_{c,v}(\mathbf s)=\frac{\operatorname{vol}(\Omega_c(\mathbf s)\cap\mathcal V_v)}{\operatorname{vol}(\mathcal V_v)},
\end{equation}
where $\Omega_c(\mathbf{s})$ denotes the space occupied by region $c$ after the transformation in~\eqref{eq:pose}, $\mathcal{V}_v$ is the target voxel fixed in the probe frame, and $\operatorname{vol}(\cdot)$ denotes volume. The region set $\mathcal{C}$ comprises the left atrium, right atrium, myocardium, left ventricle, and right ventricle. During ventricular contraction, an increase in myocardial volume fraction may coincide with a decrease in ventricular cavity fraction within the same voxel. The regional representation captures such internal tissue variations even when whole-heart occupancy remains unchanged.

\subsection{Electromagnetic Properties and Array Excitation}\label{sec:properties}

To convert the dynamic anatomical phantom into a heterogeneous electromagnetic model, each voxel was assigned to one of 15 material classes using organ labels $L(\mathbf{x})$ and CT attenuation values $h(\mathbf{x})$. Each material moves with the tissue according to~\eqref{eq:pose}. The material index and its associated complex relative permittivity are expressed as

\begin{equation}\label{eq:material}
\begin{aligned}
m(\mathbf x)&=Q\bigl(L(\mathbf x),h(\mathbf x)\bigr)\in\mathcal M,\\
\varepsilon_{r,m}^{*}(\omega)&=\varepsilon'_{r,m}(\omega)-\mathrm j\,\frac{\sigma_m(\omega)}{\omega\varepsilon_0}.
\end{aligned}
\end{equation}
Here, $Q$ denotes the material classification rule, $\mathcal{M}$ is the set of material classes, and $\varepsilon_{r,m}'$ and $\sigma_{m}$ represent the frequency-dependent real relative permittivity and effective conductivity, respectively~\cite{Gabriel1996,ITIS2022Tissue}. The time convention is $\exp(\mathrm{j}\omega\tau)$, where $\mathrm{j}$ is the imaginary unit, $\omega$ is angular frequency, $\tau$ denotes time, and $\varepsilon_{0}$ is the vacuum permittivity.

Each cardiopulmonary state was treated as a fixed anatomical configuration during full-wave simulation. For excitation at transmit port $t$, electromagnetic propagation is governed by the time-domain Maxwell curl equations.

\begin{equation}\label{eq:maxwell}
\begin{aligned}
\nabla\times\mathbf E&=-\partial_\tau\mathbf B,\\
\nabla\times\mathbf H&=\mathbf J_{\mathrm{tx}}+\mathbf J_{\mathrm c}+\partial_\tau\mathbf D.
\end{aligned}
\end{equation}
The field quantities $\mathbf{E}$, $\mathbf{H}$, $\mathbf{B}$, and $\mathbf{D}$ denote the electric field, magnetic field, magnetic flux density, and electric displacement, respectively, while $\mathbf{J}_{\mathrm{tx}}$ and $\mathbf{J}_{\mathrm{c}}$ represent the impressed and conduction current densities. Using the complex relative permittivity in~\eqref{eq:material}, the combined conduction and displacement current densities in~\eqref{eq:maxwell} can be expressed in the \mbox{frequency domain as}

\begin{equation}\label{eq:phasor}
\begin{aligned}
\nabla\times\widetilde{\mathbf H}-\widetilde{\mathbf J}_{\mathrm{tx}}&=\widetilde{\mathbf J}_{\mathrm c}+\mathrm j\omega\widetilde{\mathbf D}\\
&=\bigl[\sigma_m(\omega)+\mathrm j\omega\varepsilon_0\varepsilon'_{r,m}(\omega)\bigr]\widetilde{\mathbf E}\\
&=\mathrm j\omega\varepsilon_0\varepsilon^*_{r,m}(\omega)\widetilde{\mathbf E},
\end{aligned}
\end{equation}
where tildes denote phasor quantities. Equation~\eqref{eq:maxwell} was solved using a gprMax-based finite-difference time-domain solver~\cite{Yee1966,Warren2016gprMax}, with a grid spacing of 3\,mm, a time step of approximately 5\,ps, and a simulation duration of 14\,ns. Material dispersion was characterized using a three-pole Debye model with the baseline parameters listed in Table~\ref{tab:dielectric}.

\begin{equation}\label{eq:debye}
\varepsilon^*_{r,m}(\omega)=\varepsilon_{\infty,m}+\sum_{p=1}^{3}\frac{\Delta\varepsilon_{m,p}}{1+\mathrm j\omega\tau_p}+\frac{\sigma_{0,m}}{\mathrm j\omega\varepsilon_0}.
\end{equation}
In this model, $\varepsilon_{\infty,m}$ is the high-frequency relative permittivity, $\Delta\varepsilon_{m,p}$ denotes the dielectric strength of pole $p$, and $\tau_{p}$ is the corresponding relaxation time, set to 10, 100, and 1000\,ps for the three poles. The static conductivity $\sigma_{0,m}$ contributes to the effective conductivity in~\eqref{eq:material}.

\begin{table}[!t]
\caption{Baseline Debye Parameters for Tissues and Air}
\label{tab:dielectric}
\centering\footnotesize
\setlength{\tabcolsep}{1.4pt}
\renewcommand{\arraystretch}{1.06}
\begin{tabular*}{\columnwidth}{@{\extracolsep{\fill}}lrrrrr@{}}
\toprule
Material & $\varepsilon_\infty$ & $\Delta\varepsilon_1$ & $\Delta\varepsilon_2$ & $\Delta\varepsilon_3$ & $\sigma_0$ (S/m)\\
\midrule
Air & 1.000 & 0 & 0 & 0 & 0\\
Skin & 13.496 & 23.452 & 4.174 & 45.981 & 0.3178\\
Bone & 1.000 & 10.207 & 1.550 & 3.731 & 0.0504\\
Blood & 10.878 & 47.186 & 4.014 & 14.211 & 1.2017\\
Liver & 7.236 & 34.995 & 4.884 & 34.104 & 0.3603\\
Stomach & 12.800 & 49.383 & 3.525 & 12.690 & 0.8664\\
Colon & 11.627 & 41.471 & 5.196 & 34.985 & 0.5535\\
Spleen & 11.779 & 39.485 & 6.128 & 47.092 & 0.6284\\
Brain & 9.818 & 32.094 & 4.072 & 30.648 & 0.3271\\
Esophagus & 12.800 & 49.383 & 3.525 & 12.690 & 0.8664\\
Spinal cord & 8.025 & 21.582 & 3.067 & 22.483 & 0.2551\\
Lung & 5.351 & 14.800 & 1.976 & 13.495 & 0.2578\\
Muscle & 14.376 & 38.324 & 2.777 & 12.069 & 0.6744\\
Myocardium & 11.895 & 41.611 & 6.691 & 48.764 & 0.5527\\
Adipose tissue & 3.374 & 7.452 & 0.640 & 1.545 & 0.0611\\
\bottomrule
\end{tabular*}
\end{table}

In addition to motion-induced changes in tissue geometry, the electromagnetic model accounts for respiration-induced variations in lung dielectric properties. For each scan, a quadratic was fitted to the relative lung volume $V_{\mathrm{lung}}(e)/V_{\mathrm{lung}}(0)$ at $e = 0,\ 0.5,\ 1$. The difference between each lung coefficient and its air value was scaled by the reciprocal of the fitted volume ratio. Material parameters within each simulation grid cell were averaged by volume fraction. For each cardiopulmonary state, the transmitters were modeled as equivalent current sources parallel to the probe plane and excited sequentially with a Ricker pulse centered at 1.3\,GHz. Each received spectrum was normalized by the excitation spectrum and corrected for gain and sampling to obtain the complex link response. These state-dependent responses provide the basis for the frequency sampling and multichannel representation described in Section~\ref{sec:sampling}.

\subsection{Frequency Sampling and Channel Order}\label{sec:sampling}

To construct a consistent multichannel response library across cardiopulmonary states, consider an array with $N_{\mathrm{T}}$ transmit ports and $N_{\mathrm{R}}$ receive ports, and $G$ frequencies per transmit--receive link. Here, $N_{\mathrm{T}} = N_{\mathrm{R}} = 4$ and $G = 32$. Let $A_{rt}(f;\mathbf{s})$ denote the complex response at receive port $r$ when port $t$ transmits at frequency $f$ in state $\mathbf{s}$. The transmitters use interleaved frequencies within each group, as shown in Fig.~\ref{fig:ports}(b), and all receivers record the response simultaneously. The normalized frequency coordinate and its corresponding sampling frequency are defined as

\begin{equation}\label{eq:sampling}
\begin{aligned}
q_{gt}&=\frac{i_{gt}}{N_f-1},\qquad 0\le i_{gt}<N_f,\\
 f_{gt}&=f_{\mathrm L}+Bq_{gt},
\end{aligned}
\end{equation}
where $i_{gt}$ is the frequency index of transmitter $t$ in group $g$, $N_{f}$ is the number of equally spaced candidate frequencies including both band endpoints, and $f_{\mathrm{L}}$ and $B$ denote the lower frequency and bandwidth, respectively. We index $g$, $t$, and $r$ from zero. Set $N_{f} = 2GN_{\mathrm{T}}$ and select the odd indices $i_{gt} = 2(gN_{\mathrm{T}} + t) + 1$. The primary band (800--1800\,MHz) is used for RF sequence synthesis, while the comparison band (700--1900\,MHz) assesses the effect of frequency sampling on interpolation accuracy for the full RF response and cardiac difference. Both schemes share a nominal center frequency of 1300\,MHz, identical array configurations and sample counts, and the same underlying full-wave solutions. Adjacent frequencies for each transmitter differ by 31.37 and 37.65\,MHz in the primary and comparison schemes, respectively.

Ordering the complex responses by frequency group, transmit port, and receive port yields the observation vector $\mathbf{X}(\mathbf{s}) \in \mathbb{C}^{N_{\mathrm{ch}}}$ according to

\begin{equation}\label{eq:channel}
\begin{aligned}
\nu&=(gN_{\mathrm T}+t)N_{\mathrm R}+r,\\
 X_\nu(\mathbf s)&=A_{rt}(f_{gt};\mathbf s).
\end{aligned}
\end{equation}
Here, $\nu$ denotes the channel index, and $N_{\mathrm{ch}} = GN_{\mathrm{T}}N_{\mathrm{R}}$ is the total number of complex channels per state. The 16 links provide 512 complex channels per state, forming a consistently ordered full-wave response library for subsequent temporal synthesis. The RF heat map in Fig.~\ref{fig:workflow}(c) summarizes noiseless responses by link. After temporal mean removal from each channel, the root mean square (RMS) was computed across the 32 frequencies of each link in each 0.1-s interval and normalized by the corresponding 30-s RMS.
\section{Synchronized RF and Tissue Data Generation}\label{sec:synthesis}

\subsection{Physiological Motion Coordinate Generation}\label{sec:physiology}

To introduce temporal physiological variations into the CT-derived digital phantoms, cardiac beat timing and relative respiratory amplitude are mapped to the motion coordinates defined in Section~\ref{sec:motion}. In PhantomRF-Cardio, each heartbeat is identified by the R peak of the electrocardiogram (ECG) recorded simultaneously with respiration. The physiological recordings are obtained independently of the CT scans, allowing different recorded rhythms to drive the same anatomical model. Let $t_{k}$ and $t_{k + 1}$ denote consecutive beat times. For $t_{k} \leq t < t_{k + 1}$, the normalized cardiac phase and corresponding contraction coordinate are given by

\begin{equation}\label{eq:phase}
\begin{aligned}
\phi(t)&=\frac{t-t_k}{t_{k+1}-t_k},\\
 b(t)&=g_{\mathrm{cine}}\bigl(\phi(t)\bigr).
\end{aligned}
\end{equation}
Here, $g_{\mathrm{cine}}$ denotes the contraction function obtained by shape-preserving piecewise cubic Hermite interpolation of a contraction curve derived from cine MRI. The cardiac phase resets at each heartbeat, and the beat intervals spanning the window boundaries are retained to determine the phase of the first and last frames. This formulation adapts the temporal progression of cardiac contraction to recorded beat-to-beat intervals while preserving the anatomical motion constraints of each phantom.

Respiratory motion is parameterized by the relative amplitude of the recorded respiratory signal. Each nonconstant respiratory trace is normalized over its amplitude range, linearly interpolated at the RF frame times, and polarity-reversed to obtain the exhalation coordinate

\begin{equation}\label{eq:respiration}
e(t)=1-\frac{r(t)-r_{\min}}{r_{\max}-r_{\min}},
\end{equation}
where $r(t)$ denotes the filtered respiratory signal before clipping, and $r_{\min}$ and $r_{\max}$ are its minimum and maximum values over the segment. The values $e = 0$ and $e = 1$ correspond to the inspiratory and expiratory extremes, respectively. The normalized coordinate characterizes relative respiratory excursion, whereas the subject-specific motion model determines the corresponding spatial displacement of thoracic tissues.

\begin{figure*}[!t]
\centering
\includegraphics[width=0.78\linewidth]{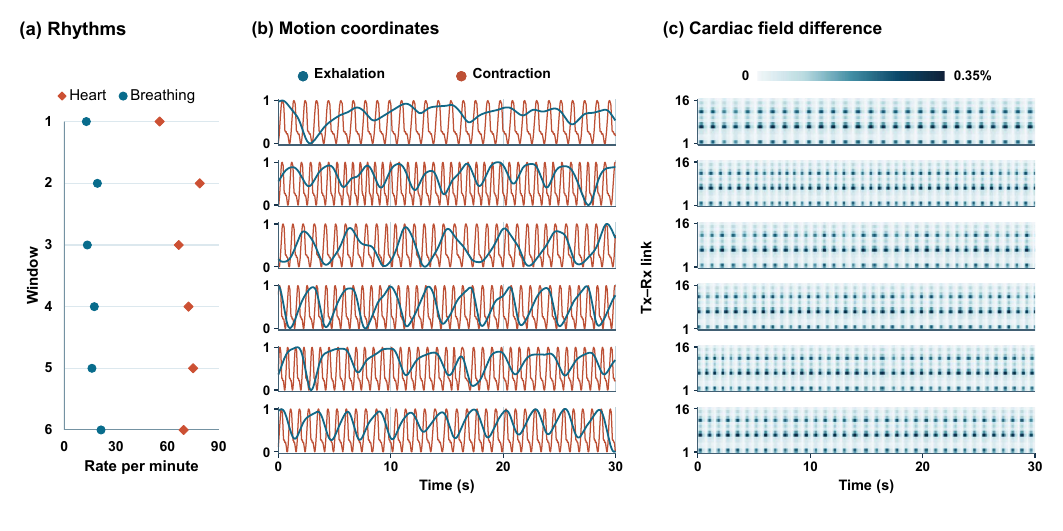}
\caption{State-space-based RF sequence synthesis under six physiological rhythms within the same thoracic phantom. (a) Heart and respiratory rates. (b) Physiological trajectories parameterized by exhalation and contraction coordinates. (c) Relative magnitude of contraction-induced RF responses for~each~\mbox{transmit--receive link.}}
\label{fig:rhythms}
\end{figure*}

\subsection{State-Space Modeling and RF Sequence Synthesis}\label{sec:stateSpace}

Different physiological rhythms may traverse the same cardiopulmonary states within a given thoracic phantom. This property allows the electromagnetic responses to be parameterized in a two-dimensional state space rather than recomputed independently at every temporal frame. The normalized exhalation and contraction axes are divided into $J$ and $K$ equal intervals, respectively, yielding the discrete state grid

\begin{equation}\label{eq:grid}
\begin{aligned}
\mathbf s_{jk}&=(j/J,k/K),\quad\mathbf X_{jk}=\mathbf X(\mathbf s_{jk}),\\
&\quad 0\le j\le J,\quad 0\le k\le K.
\end{aligned}
\end{equation}
Here, $\mathbf{X}_{jk}$ is the full-wave array response at state $\mathbf{s}_{jk}$, and the corresponding RF response and regional tissue fractions share the state index $(K + 1)j + k$. Setting $J = 8$ and $K = 4$ yields 45 nodes per scan, comprising nine exhalation levels and five contraction levels. Six additional states per scan are reserved for interpolation accuracy assessment. The resulting state grid establishes a common parameterization for electromagnetic responses and spatial tissue distributions.

At frame $n$ of window $w$, the physiological coordinates obtained from~\eqref{eq:phase} and~\eqref{eq:respiration} define the instantaneous state $\mathbf{s}_{w}[n] = (e_{w}[n],b_{w}[n])$. To synthesize RF responses at intermediate states, tensor-product cubic spline interpolation is performed over the precomputed full-wave response library. The interpolated noiseless response and the RF observation with an optional perturbation are expressed as

\begin{equation}\label{eq:spline}
\begin{aligned}
\widehat{\mathbf X}(e,b)&=\sum_{j=0}^{J}\sum_{k=0}^{K}a_j(e)d_k(b)\,\mathbf X_{jk},\\
\mathbf X_w[n]&=\widehat{\mathbf X}\bigl(\mathbf s_w[n]\bigr)+\boldsymbol{\eta}_w[n],
\end{aligned}
\end{equation}
\looseness=-1 where $a_{j}(e)$ and $d_{k}(b)$ are the cubic spline basis functions along the exhalation and contraction axes, respectively, with not-a-knot boundary conditions on both axes. Each basis function equals one at its corresponding node and zero at the remaining nodes along the same axis. All complex RF channels share the same interpolation weights. The optional perturbation $\boldsymbol{\eta}_{w}[n]$ may be correlated across channels, with a fixed random seed assigned to each pairing. Stacking the $N$ frames in temporal order yields an $N \times N_{\mathrm{ch}}$ complex matrix, where $0 \leq n < N$. At a sampling rate of 50\,Hz, each 30-s window contains 1500 frames. For a single thoracic phantom, the six pairs of heart and respiratory rates in Fig.~\ref{fig:rhythms}(a) generate the six state trajectories shown in Fig.~\ref{fig:rhythms}(b). Consequently, different temporal RF sequences can be synthesized from the same full-wave response library without additional full-wave simulations.

\subsection{Cardiac Response Extraction at Fixed Respiration}\label{sec:cardiac}

The synthesized RF responses contain electromagnetic variations associated with both cardiac contraction and respiration. To characterize the contribution of cardiac contraction under a controlled respiratory condition, each cardiopulmonary state is compared with its corresponding diastolic state at the same exhalation level. The contraction-induced RF difference and its relative magnitude are defined as

\begin{equation}\label{eq:delta}
\begin{aligned}
\Delta\mathbf X(e,b)&=\mathbf X(e,b)-\mathbf X(e,0),\\
 \rho(e,b;b_{\mathrm{ref}})&=\frac{\lVert\Delta\mathbf X(e,b)\rVert_2}{\lVert\mathbf X(e,b_{\mathrm{ref}})\rVert_2}.
\end{aligned}
\end{equation}
Here, $\Delta\mathbf{X}(e,b)$ represents the RF response variation induced by cardiac contraction relative to diastole at a fixed exhalation level, and $b_{\mathrm{ref}}$ denotes the reference contraction coordinate used for normalization. For a nonzero reference norm, the relative magnitude $\rho$ is reported as a percentage. By maintaining a constant respiratory coordinate, this formulation excludes variations arising solely from changes in the modeled respiratory state. The same reference principle is applied to the regional tissue changes illustrated in Fig.~\ref{fig:fractions}.

For the held-out states of both additional clinical scans, normalization is performed with respect to the diastolic response ($b_{\mathrm{ref}} = 0$). The temporal profiles in Fig.~\ref{fig:rhythms}(c) are obtained from the noiseless interpolated responses in~\eqref{eq:spline}, with $b_{\mathrm{ref}} = b$. For each transmit--receive link, the numerator comprises only its associated frequency channels, whereas the denominator includes all RF channels at the current frame. The color intensity represents the mean relative magnitude over each 0.1-s interval. This differential representation enables separate assessment of whether state-space interpolation preserves the weaker contraction-induced RF variations.

\subsection{Interpolation of Regional Tissue Fractions}\label{sec:tissue}

To establish spatial tissue references corresponding to the synthesized RF observations, the five cardiac regions at each state-space node are projected onto a common target grid fixed to the probe frame. The regional volume fractions are computed according to~\eqref{eq:fraction}. The target grid comprises $40 \times 40 \times 32$ voxels with an isotropic spacing of 6\,mm, covering a physical volume of $240 \times 240 \times 192$\,mm. To reduce storage requirements, the regional tissue fractions are quantized as unsigned $d$-bit integers and decoded as

\begin{equation}\label{eq:decode}
V_{c,v}(\mathbf s_{jk})=\frac{U_{c,v}^{jk}}{2^d-1}\approx F_{c,v}(\mathbf s_{jk}).
\end{equation}
Here, $U_{c,v}^{jk}$ denotes the quantized volume fraction of region $c$ in voxel $v$ at state $\mathbf{s}_{jk}$. A 16-bit representation ($d = 16$) is adopted, and subsequent interpolation and differencing are performed using the decoded floating-point values.

For an arbitrary cardiopulmonary state $(e,b)$, the neighboring grid nodes are identified by $j = \min(\lfloor Je\rfloor,J - 1)$ and $k = \min(\lfloor Kb\rfloor,K - 1)$. Defining the local interpolation coordinates as $\alpha = Je - j$ and $\beta = Kb - k$, the regional tissue fraction is obtained by bilinear interpolation.

\begin{equation}\label{eq:bilinear}
\widehat V_{c,v}(e,b)=\sum_{p,q=0}^{1}\ell_p(\alpha)\ell_q(\beta)\,V_{c,v}(\mathbf s_{j+p,k+q}),
\end{equation}
where $\ell_{0}(x) = 1 - x$ and $\ell_{1}(x) = x$ are the linear basis functions. Since the four interpolation weights are nonnegative and sum to one, the interpolated fraction remains within the range of the four neighboring values. Evaluating the regional fractions along the same physiological state trajectory used for RF synthesis enables time-resolved 3-D tissue distributions to be generated without repeating anatomical deformation and voxel projection for every frame.

\subsection{Synchronized RF Observations and Tissue References}\label{sec:pairing}

The proposed framework establishes temporal correspondence between RF observations and spatial tissue distributions by evaluating the two state-space interpolants at identical physiological coordinates. Let $\widehat{\mathbf{V}}(\mathbf{s})$ collect the interpolated volume fractions of the five cardiac regions over all target voxels. Evaluating~\eqref{eq:spline} and~\eqref{eq:bilinear} at the same instantaneous state yields the synchronized RF--tissue pair

\begin{equation}\label{eq:pair}
\mathcal P_w[n]=\bigl(\mathbf X_w[n],\widehat{\mathbf V}(\mathbf s_w[n])\bigr),\quad 0\le n<N.
\end{equation}
Although the two interpolants employ different interpolation weights, they share the same physiological state coordinates $\mathbf{s}_{w}[n]$. Consequently, variations in cardiac and respiratory rhythms jointly determine the temporal evolution of RF responses and regional tissue distributions. The optional perturbation affects only the RF observation, leaving the corresponding spatial reference unchanged.

In addition to the framewise tissue distributions, two scan-level reference maps are defined to facilitate comparisons across different physiological rhythms associated with the same anatomical phantom. At a fixed grid exhalation coordinate $e_{*}$, the diastolic and systolic endpoints are selected as $\mathbf{s}_{0} = \left( e_{*},0 \right)$ and $\mathbf{s}_{1} = \left( e_{*},1 \right)$, respectively. The whole-heart occupancy and regional tissue-change maps are defined as

\begin{equation}\label{eq:maps}
\begin{aligned}
Y_v^{\mathrm{occ}}&=\sum_{c\in\mathcal C}V_{c,v}(\mathbf s_0),\\
Y_v^{\mathrm{chg}}&=\sum_{c\in\mathcal C}\bigl|V_{c,v}(\mathbf s_1)-V_{c,v}(\mathbf s_0)\bigr|.
\end{aligned}
\end{equation}
Here, $Y_{v}^{\mathrm{occ}}$ represents the fraction of voxel $v$ occupied by the heart at diastole, whereas $Y_{v}^{\mathrm{chg}}$ quantifies the magnitude of regional tissue changes between the two cardiac endpoints. Setting $e_{*} = 0.5$ places these endpoints at state indices 20 and 24, respectively. Unlike a representation based solely on whole-heart occupancy, the summation of absolute regional changes preserves local exchanges between myocardial tissue and blood within the same voxel. The resulting tissue-change map quantifies variations in local tissue composition without assigning a direction of displacement.

\begin{figure}[!t]
\centering
\includegraphics[width=0.76\linewidth]{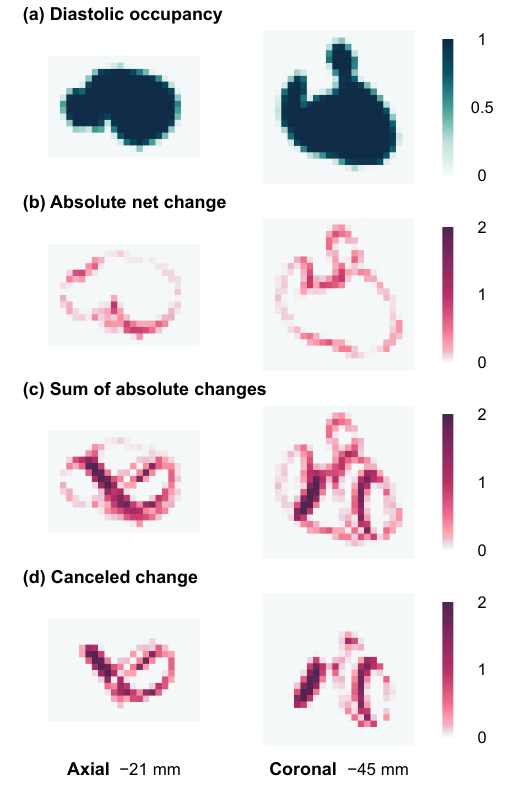}
\caption{Voxelwise representation of cardiac tissue changes at a fixed exhalation coordinate of 0.5. (a) Diastolic whole-heart occupancy $Y^{\mathrm{occ}}$. (b) Absolute change in whole-heart occupancy $B$. (c) Sum of absolute regional tissue changes $Y^{\mathrm{chg}}$. (d) Regional tissue changes canceled by pooling $C$.}
\label{fig:fractions}
\end{figure}

To quantify the information lost when regional tissue fractions are pooled before differencing, define the signed regional change as $\Delta V_{c,v} = V_{c,v}(\mathbf{s}_{1}) - V_{c,v}(\mathbf{s}_{0})$. The absolute change in whole-heart occupancy and the amount of canceled regional change are then given by

\begin{equation}\label{eq:cancellation}
B_v=\Bigl|\sum_{c\in\mathcal C}\Delta V_{c,v}\Bigr|,\quad C_v=Y_v^{\mathrm{chg}}-B_v\ge 0.
\end{equation}
The nonnegativity of $C_{v}$ follows from the triangle inequality. If one regional fraction increases while another decreases within the same voxel, their signed changes partially cancel when the regions are pooled, yielding $C_{v} > 0$. The axial and coronal sections in Fig.~\ref{fig:fractions} illustrate the spatial distribution of this cancellation. In the illustrated example, $\sum_v C_{v}/\sum_v Y_{v}^{\mathrm{chg}} = 55.58\%$. This result demonstrates that whole-heart occupancy changes alone may substantially underestimate internal variations in cardiac tissue composition.

For each CT scan, the stored physiological trajectories and state-space tissue fractions enable the regeneration of framewise spatial references according to~\eqref{eq:pair}. The RF observation windows and their shared scan-level reference maps are grouped as

\begin{equation}\label{eq:dataset}
\mathcal D_i=\bigl(\{(\mathbf X_{iw},\mathbf s_{iw})\}_{w=1}^{W_i},\mathbf Y_i^{\mathrm{occ}},\mathbf Y_i^{\mathrm{chg}}\bigr).
\end{equation}
Here, $W_{i}$ denotes the number of physiological windows paired with scan $i$, and $\mathbf{X}_{iw}$ and $\mathbf{s}_{iw}$ represent the RF observation matrix and physiological state trajectory of window $w$, respectively. The resulting paired representation provides both time-resolved regional tissue distributions along individual physiological trajectories and common spatial reference maps for comparisons across rhythms, supporting the development and quantitative evaluation of RF cardiac imaging methods.
\section{Dataset Construction and Technical Validation}\label{sec:validation}

The proposed framework was used to construct the PhantomRF-Cardio dataset from CT-derived thoracic models and independently acquired physiological recordings. Technical validation was conducted to assess the accuracy of state-space interpolation, the reproducibility of physiological motion coordinates, and the effects of electromagnetic and anatomical modeling on the generated data.

\subsection{Construction of the PhantomRF-Cardio Dataset}\label{sec:dataset}

\looseness=-1 All 1,228 CT scans in version 2.0.1 of the TotalSegmentator dataset~\cite{Wasserthal2023,TotalDataset} were screened. CT-Lite images and organ labels~\cite{CTLITE} provided the thoracic anatomy, and MedOtter annotations~\cite{MedOtter} distinguished the myocardium from the four cardiac chambers. After screening for thoracic extent, cardiac annotations, chamber dimensions, and field-of-view boundaries, 290 scans from individuals aged 21--94 years were retained (169 male and 121 female). Fourteen scans met both coverage criteria for organ labels and image intensities. The other 276 had incomplete coverage or insufficient margins in some regions, such as a partially missing posterior chest wall. The 290 scans yielded 13,050 grid states for sequence generation and 1,740 held-out states for evaluation. The resulting 14,790 direct solutions include 870 held-out pairs. Each pair comprises a contracted state and a diastolic state at the same exhalation level.

\begin{table}[!t]
\caption{Composition of the Main Dataset and Sleep Challenge}
\label{tab:splits}
\centering\footnotesize
\renewcommand{\arraystretch}{1.12}
\setlength{\tabcolsep}{1.4pt}
    \begin{tabular*}{\columnwidth}{@{\extracolsep{\fill}}lrrrrr@{}}
\toprule
Partition & CT scans & Donors & Segments & Windows & Frames\\
\midrule
\shortstack[l]{Training and\\development} & 258 & 36 & 148 & 1,548 & 2,322,000\\
Validation & 17 & 12 & 48 & 102 & 153,000\\
Test & 15 & 12 & 48 & 90 & 135,000\\
\midrule
Main dataset & 290 & 60 & 244 & 1,740 & 2,610,000\\
Sleep challenge & 5 & 4 & 20 & 20 & 30,000\\
\bottomrule
\end{tabular*}
\end{table}

The main rhythm library contains 244 segments from 60 donors, including 160 from Fantasia~\cite{Fantasia} and 84 from the Combined Measurement of ECG, Breathing and Seismocardiograms (CEBS) database~\cite{Cebs}. Each CT scan was paired with one segment from each of six different donors. Each pairing yielded one window, and a segment could be paired with multiple scans. Because the windows from a given scan share the same anatomy and target maps, each scan was assigned to a single partition, and rhythm donors were also kept separate across partitions. The training and development, validation, and test partitions in Table~\ref{tab:splits} contain 258, 17, and 15 scans, respectively, yielding 1,740 primary windows and 2,610,000 frames. To examine the effect of changing the source of the rhythms, 20 segments from four donors in the MIT-BIH Polysomnographic Database~\cite{Sleep} were paired with five test scans. This sleep challenge was evaluated separately. Including these 20 windows brings the dataset to 1,760 windows and 2,640,000 frames. These totals exclude the two additional clinical scans and their 12 evaluation windows.

\subsection{Interpolation Accuracy and Frequency Sampling}\label{sec:errors}

To quantify the accuracy of state-space interpolation, three additional state pairs were selected outside the 45-node grid for each thoracic model. The contracted states of pairs P1, P2, and P3 were located at $(e,b)=(0.216,0.783)$, $(0.582,0.437)$, and $(0.919,0.936)$, respectively. Each contracted state was paired with its diastolic counterpart at the same exhalation level. The resulting 870 state pairs were evaluated against direct full-wave simulations without additive noise.

\begin{figure*}[!t]
\centering
\includegraphics[width=0.84\linewidth]{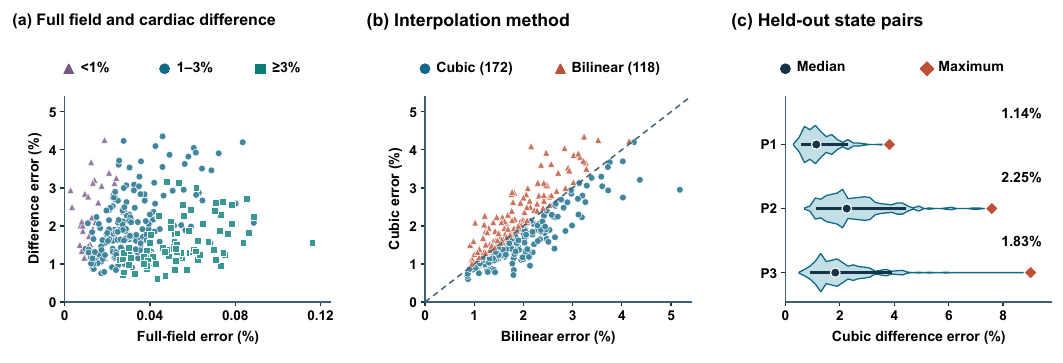}
\caption{Interpolation errors at held-out states in the main dataset. (a) Full-field and cardiac difference errors grouped by relative cardiac signal magnitude. (b) Cardiac difference errors with bilinear and cubic spline interpolation. (c) Error distributions for the three held-out pairs.}
\label{fig:interpolation}
\end{figure*}

For a nonzero reference vector $\mathbf{Z}$ and its interpolated estimate $\widehat{\mathbf{Z}}$, the relative error is

\begin{equation}\label{eq:relative}
E(\mathbf Z)=\frac{\lVert\widehat{\mathbf Z}-\mathbf Z\rVert_2}{\lVert\mathbf Z\rVert_2}.
\end{equation}

\begin{table}[!t]
\caption{Relative Interpolation Errors at Held-Out States (\%)}
\label{tab:errors}
\centering\footnotesize
\renewcommand{\arraystretch}{1.12}
\setlength{\tabcolsep}{1pt}
\begin{tabular*}{\columnwidth}{@{\extracolsep{\fill}}l*{6}{r}@{}}
\toprule
& \multicolumn{2}{c}{\shortstack{Main dataset\\(290 scans)}} & \multicolumn{2}{c}{\shortstack{Windowed\\export}} & \multicolumn{2}{c}{\shortstack{DICOM\\series}}\\
\cmidrule(lr){2-3}\cmidrule(lr){4-5}\cmidrule(lr){6-7}
Quantity & Median & P95 & Median & Maximum & Median & Maximum\\
\midrule
\shortstack[l]{Full field,\\primary} & 0.0312 & 0.0731 & 0.0605 & 0.1285 & 0.0277 & 0.0611\\
\shortstack[l]{Cardiac difference,\\primary} & 1.77 & 3.62 & 2.37 & 3.95 & 2.38 & 2.38\\
\addlinespace[2pt]
\shortstack[l]{Full field,\\comparison} & 0.0317 & 0.0734 & 0.0576 & 0.1278 & 0.0279 & 0.0628\\
\shortstack[l]{Cardiac difference,\\comparison} & 1.81 & 3.72 & 2.46 & 4.18 & 2.46 & 2.52\\
\addlinespace[2pt]
Tissue fractions & 1.48 & 1.65 & 1.25 & 1.35 & 1.76 & 1.86\\
\shortstack[l]{Signed tissue\\differences} & 2.72 & 2.96 & 2.61 & 4.47 & 3.21 & 5.38\\
\bottomrule
\end{tabular*}
\end{table}

For the full field, $\mathbf{Z} = \mathbf{X}(e,b)$. For the cardiac difference, $\mathbf{Z} = \Delta\mathbf{X}(e,b)$. Let $\boldsymbol{\delta}(e,b) = \widehat{\mathbf{X}}(e,b) - \mathbf{X}(e,b)$ denote the interpolation residual. The error in the cardiac difference follows from~\eqref{eq:delta} as

\begin{equation}\label{eq:residual}
\widehat{\Delta\mathbf X}(e,b)-\Delta\mathbf X(e,b)=\boldsymbol{\delta}(e,b)-\boldsymbol{\delta}(e,0).
\end{equation}
Interpolation errors common to the contracted and diastolic states are canceled by subtraction. However, state-dependent residuals remain and may become significant relative to the substantially weaker cardiac component.

For tissue fractions, the reference was the direct projection at each held-out state. The fractions across all voxels and regions were stacked into a vector $\mathbf{V}$ of directly projected fractions, with $\widehat{\mathbf{V}}$ denoting the interpolated estimate, and~\eqref{eq:relative} was applied to both $\mathbf{V}(e,b)$ and $\mathbf{V}(e,b) - \mathbf{V}(e,0)$. The latter retains the sign of each regional change. For the cohort estimates in Table~\ref{tab:errors}, the median error across the three pairs was first obtained for each of the 290 scans, followed by calculation of the median and 95th percentile (P95) of these scan-level errors. For each additional clinical scan, the median and maximum over its three pairs are reported. The scans are distinguished by input format, a windowed export and a Digital Imaging and Communications in Medicine (DICOM) series.

In the main dataset, the maximum round-trip displacement error was $2.99 \times 10^{- 4}$\,mm, and the maximum material partition error computed from the tissue fractions was $2.38 \times 10^{- 7}$. Under the primary sampling scheme, the median ratio of the cardiac difference norm to the full-field norm was 2.07\%. As shown in Fig.~\ref{fig:interpolation}(a), where each point represents one CT scan, errors in the cardiac difference varied severalfold among scans with similar full-field errors. The median relative errors for cubic spline interpolation reported in Table~\ref{tab:errors} were 0.0312\% for the full field and 1.77\% for the cardiac difference under the primary scheme. The corresponding medians under the comparison scheme were 0.0317\% and 1.81\%, respectively. Bilinear interpolation yielded median relative errors of 1.48\% for the tissue fractions and 2.72\% for their signed differences.

The 172 points below the line of equality in Fig.~\ref{fig:interpolation}(b) represent scans for which cubic splines gave a smaller cardiac difference error. Bilinear interpolation performed better on the remaining 118 scans. Although cubic splines reduced the error for most scans, P95 increased from 3.28\% with bilinear interpolation to 3.62\% with cubic splines. The distributions in Fig.~\ref{fig:interpolation}(c) separate the cubic spline errors by state pair. Their widths indicate the number of scans in bins of 0.2 percentage points, and the lines span the 5th to 95th percentiles. P2 had the highest median error (2.25\%), whereas P3 had the largest individual error (9.01\%).

\subsection{Consistency of Physiological Motion Coordinates}\label{sec:consistency}

The reproducibility of the physiological motion coordinates was assessed by independently recomputing the contraction and exhalation trajectories for a representative 30-s window. Extending the ECG R-peak sequence by one R--R interval at each boundary enabled phase estimation over the entire window. The maximum absolute difference between the recomputed and stored contraction coordinates was $3.6 \times 10^{- 9}$.

For respiration, applying the normalization in~\eqref{eq:respiration} before clipping reproduced the stored exhalation coordinates at all 1500 frames. In contrast, normalizing the trace after polarity reversal and clipping resulted in a maximum absolute difference of 0.183 and a root mean squared difference of 0.0525. These results indicate that the preprocessing order must be preserved to ensure reproducibility of the physiological trajectories and their associated RF responses and tissue maps.

\subsection{Electromagnetic Model Verification and Noise Sensitivity}\label{sec:noise}

The held-out states test interpolation against direct solutions from the same solver. To check the material response separately, we evaluated~\eqref{eq:debye} for all 15 material classes at 128 frequencies spanning 704.7\,MHz to 1.90\,GHz. The unrounded coefficients underlying Table~\ref{tab:dielectric} were used. Across the 1920 material--frequency combinations, the median and maximum relative errors with respect to the tabulated complex permittivities were 0.0664\% and 0.289\%, respectively.

To examine source--receiver symmetry in a separate two-dimensional (2-D) simulation, the transverse section with the largest whole-heart area in one thoracic model was selected. A 2-D Yee solver updated the out-of-plane electric field, the in-plane magnetic field, and all three Debye polarizations on a 3-mm grid. The boundary comprised ten cells with graded conductivity. The time step was 92\% of the 2-D Courant limit. Four source patches were placed in air along the anterior chest wall, each centered two cells from the body surface. Each $3 \times 3$ patch was sequentially excited with a Gaussian-modulated sinusoid, and the field was sampled at all four patch centers for 1050 time steps. For the $4 \times 4$ response matrix $\mathbf{A}$ at 1.30\,GHz, the relative asymmetry was measured as

\begin{equation}\label{eq:symmetry}
\xi=\frac{\lVert\mathbf A-\mathbf A^{\mathrm T}\rVert_{\mathrm F}}{\lVert\mathbf A\rVert_{\mathrm F}}.
\end{equation}
Here, $\lVert\cdot\rVert_{\mathrm F}$ denotes the Frobenius norm. At $e = b = 0.5$, $\xi = 2.31 \times 10^{- 4}$ was obtained, indicating close numerical agreement between reciprocal responses in the examined 2-D configuration. This result provides a configuration-specific consistency check rather than a direct verification of the 3-D array. The same 2-D model was used to assess the sensitivity of a regression baseline to noise. Contraction changed the size of the cardiac mask, and respiration changed the effective dielectric properties of the lungs. The real and imaginary parts of the 16 responses were used to fit a ridge regression model for $b$ and an $8 \times 8$ cardiac occupancy map. The nine training states combined $e,b \in \{ 0,0.5,1\}$. Four other states, $(0.20,0.15)$, $(0.40,0.35)$, $(0.70,0.65)$, and $(0.85,0.90)$, were used for testing.

\begin{table}[!t]
\caption{Ridge Regression on Four Held-Out 2-D States}
\label{tab:noise}
\centering\footnotesize
\setlength{\tabcolsep}{1.4pt}
\renewcommand{\arraystretch}{1.08}
\begin{tabular*}{\columnwidth}{@{\extracolsep{\fill}}lrrrr@{}}
\toprule
SNR (dB) & $b$ RMSE & Map RMSE & Correlation & Dice\\
\midrule
No added noise & 0.187 & 0.0058 & 0.999 & 1.000\\
30 & 0.519 & 0.0387 & 0.976 & 1.000\\
20 & 0.538 & 0.0658 & 0.924 & 0.917\\
10 & 0.542 & 0.0832 & 0.876 & 0.833\\
5 & 0.542 & 0.0832 & 0.876 & 0.833\\
0 & 0.542 & 0.0832 & 0.876 & 0.833\\
\bottomrule
\end{tabular*}
\end{table}

At each signal-to-noise ratio (SNR) in Table~\ref{tab:noise}, independent, zero-mean complex Gaussian noise was added using 20 random seeds. The expected noise power was set from the mean squared magnitude of the 16 clean responses at each state. Predictions were clipped to $[0,1]$, and the root mean squared error (RMSE) was computed for each output. Correlation was calculated over all map values, and Dice coefficients were averaged over the four states after thresholding both maps at 0.25. Medians across noise realizations are reported. The contraction RMSE rose from 0.187 without added noise to 0.519 at 30\,dB, while the median Dice coefficient remained 1.000. Thresholding can therefore hide changes in the continuous estimates. The choice of a validation metric depends on the quantity of interest~\cite{MaierHein2024Metrics}. At 10\,dB and below, the reported medians plateaued after clipping.

\subsection{Effects of Atlas Registration and Image Export}\label{sec:registration}

Two paired comparisons were conducted on 17 annotated validation scans. The first assessed how atlas registration affected the segmentation of cardiac regions. The second assessed how image export affected the segmentation of thoracic structures. Let $A$ and $B$ denote the predicted and reference masks for the same anatomical region. If at least one mask is nonempty, the Dice coefficient is

\begin{equation}\label{eq:dice}
D(A,B)=\frac{2\lvert A\cap B\rvert}{\lvert A\rvert+\lvert B\rvert}.
\end{equation}

Only the whole-heart mask from each validation scan was used for registration. The original labels for the myocardium and the four chambers served as references for computing regional Dice scores. A five-region atlas from the training set was registered to each mask by either centroid alignment or moment matching. Both methods aligned the centroids, and moment matching also aligned the covariance matrices. The atlas labels were resampled by nearest-neighbor interpolation and clipped to the whole-heart mask. The largest connected component of each region was retained, and region growing filled the unlabeled voxels. Fifteen of the 17 scans met the whole-heart Dice threshold of 0.70 before clipping. After averaging Dice across the five regions within each scan, the median across these 15 scans was 0.706 for moment matching and 0.693 for centroid alignment. As shown in Fig.~\ref{fig:validation}(c), moment matching improved the mean Dice score in 10 of the 15 scans, although the effect varied by region. LA, RA, LV, and RV denote the left atrium, right atrium, left ventricle, and right ventricle, respectively.

\begin{table}[!t]
\caption{Median Segmentation Metrics for 17 Validation Scans}
\label{tab:export}
\centering\footnotesize
\renewcommand{\arraystretch}{1.12}
\setlength{\tabcolsep}{3pt}
\begin{tabular*}{\linewidth}{@{\extracolsep{\fill}}lrrr@{}}
\toprule
Structure & Original Dice & Exported Dice & Centroid shift (mm)\\
\midrule
Heart & 0.9491 & 0.9486 & 0.34\\
Lungs & 0.9774 & 0.9777 & 0.05\\
Sternum & 0.8954 & 0.8980 & 0.85\\
\bottomrule
\end{tabular*}
\end{table}

For all 17 scans, image export with lung and soft-tissue windows was simulated, and the two sets of images were combined to recover a CT volume. The same TotalSegmentator model was applied to the original and recovered volumes, and the Dice coefficient for each structure was computed using~\eqref{eq:dice}. The median Dice scores in Table~\ref{tab:export} were similar before and after export for all three structures. The median centroid shift was below 1\,mm for each structure. The scan-level differences in Fig.~\ref{fig:validation}(d) reveal small decreases in whole-heart Dice in most scans and larger decreases in sternal Dice in a few cases.
\section{Application to Time-Resolved RF Cardiac Imaging}\label{sec:application}

\subsection{Paired Data Generation from Additional Clinical CT Scans}\label{sec:additional}

\begin{figure*}[!t]
\centering
\includegraphics[width=0.77\linewidth]{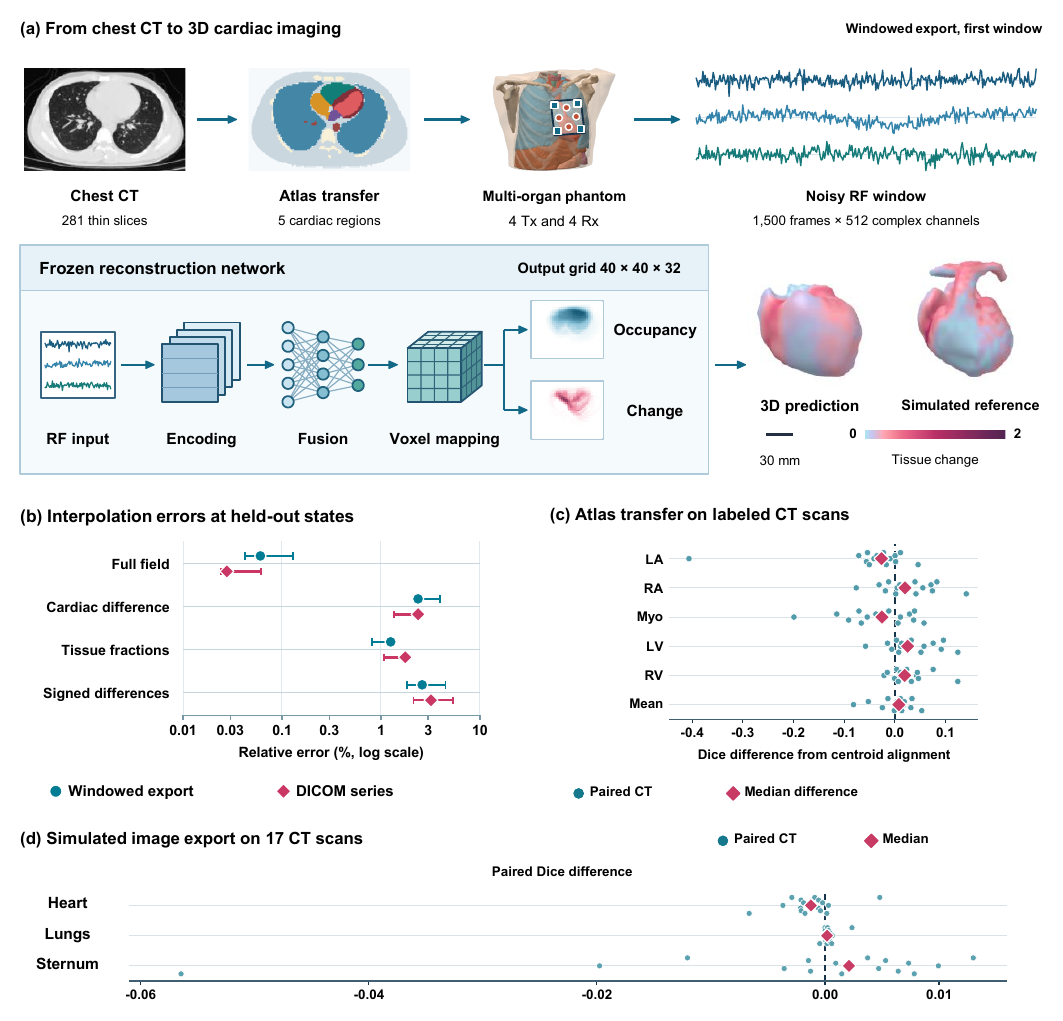}
\caption{Clinical CT modeling and error assessment. (a) Imaging pipeline. (b) Median relative interpolation errors (markers) and ranges (lines) at held-out states for both scans. (c) Regional Dice differences between registration methods. (d) Dice differences after simulated export.}
\label{fig:validation}
\end{figure*}

Two individuals outside the main dataset underwent chest CT examinations at a hospital. The procedure in Fig.~\ref{fig:validation}(a) used the same physiological rhythms to simulate RF signals and generate the corresponding tissue maps for both CT-derived models. For the first scan, in-plane spacing was estimated from orthogonal views, and the slice interval was assumed to be 1\,mm. Images exported with lung and soft-tissue windows were combined to estimate CT attenuation values. The second scan comprised 216 DICOM slices with an in-plane spacing of 0.6273\,mm and a slice interval of 1.25\,mm. Resampling to isotropic 1.5-mm voxels yielded volumes of $238 \times 188 \times 238$ and $215 \times 180 \times 215$ voxels. Because neither scan had reference chamber labels, the same five-region training atlas was registered to both whole-heart masks. Before clipping, the whole-heart Dice scores were 0.830 and 0.803, respectively. Region growing filled 14.0\% and 15.5\% of the clipped masks, respectively. The array in Fig.~\ref{fig:ports}(a) was used for both models. At each of five respiratory positions, all eight port centers lay on the body surface in the first model and at least seven did so in the second. The largest gap was 0.19\,mm.

To check how the body and organ surfaces changed during breathing and cardiac contraction, points on each surface were tracked over the first window of each model. Let $\mathbf{p}_{\ell}^{0}$ denote the reference position of point $\ell$ and $\mathbf{u}_{\ell}^{\mathrm{resp}}$ and $\mathbf{u}_{\ell}^{\mathrm{card}}$ its respiratory and cardiac displacement vectors. The position of the point in state $(e,b)$ is

\begin{equation}\label{eq:surface}
\mathbf p_\ell(e,b)=\mathbf p_\ell^0+e\,\mathbf u_\ell^{\mathrm{resp}}+b\,\mathbf u_\ell^{\mathrm{card}}.
\end{equation}

For each model, the positions in~\eqref{eq:surface} were checked on 12 surfaces over 132 frames. No part of any surface folded through itself or reversed its orientation in these frames.

To test whether the stored RF sequences could be reproduced, the same six validation trajectories were applied to both models using~\eqref{eq:spline} with $\boldsymbol{\eta}_{w}[n] = \mathbf{0}$. Let $\mathbf{X}_{w}^{\mathrm{rec}}$ and $\mathbf{X}_{w}^{\mathrm{arc}}$ denote the recomputed and stored complex matrices for window $w$, respectively. The relative error calculated with the Frobenius~norm~is

\begin{equation}\label{eq:replay}
\delta_w=\frac{\lVert\mathbf X_w^{\mathrm{rec}}-\mathbf X_w^{\mathrm{arc}}\rVert_{\mathrm F}}{\lVert\mathbf X_w^{\mathrm{arc}}\rVert_{\mathrm F}}.
\end{equation}

Across the 12 windows (18,000 frames), the relative error in~\eqref{eq:replay} ranged from $2.513 \times 10^{- 8}$ to $2.653 \times 10^{- 8}$. At the held-out states, the median relative interpolation error for the full field was below 0.1\% for both scans under the primary sampling scheme. The corresponding medians for the cardiac difference in Table~\ref{tab:errors} were similar at 2.37\% and 2.38\%. As shown in Fig.~\ref{fig:validation}(b), the median errors were 1.25\% and 1.76\% for tissue fractions and 2.61\% and 3.21\% for signed~tissue~differences.

\subsection{Reconstruction From Simulated RF Signals}\label{sec:reconstruction}

\looseness=1 To illustrate the use of PhantomRF-Cardio in time-resolved cardiac imaging, a reconstruction network with fixed weights was applied to the simulated RF sequences from the two CT-derived thoracic models. The same six physiological rhythms were used for both models, yielding 12 observation windows. For each window, only the noisy multichannel RF sequence was provided as input. The reconstruction yielded an estimated contraction trajectory and time-resolved 3-D maps of whole-heart occupancy and tissue change relative to diastole. Both maps were generated at 50\,Hz on the $40 \times 40 \times 32$ voxel grid fixed to the probe. The reference contraction coordinates and tissue maps were used \mbox{solely for evaluation.}

\begin{figure*}[!t]
\centering
\includegraphics[width=0.754\linewidth]{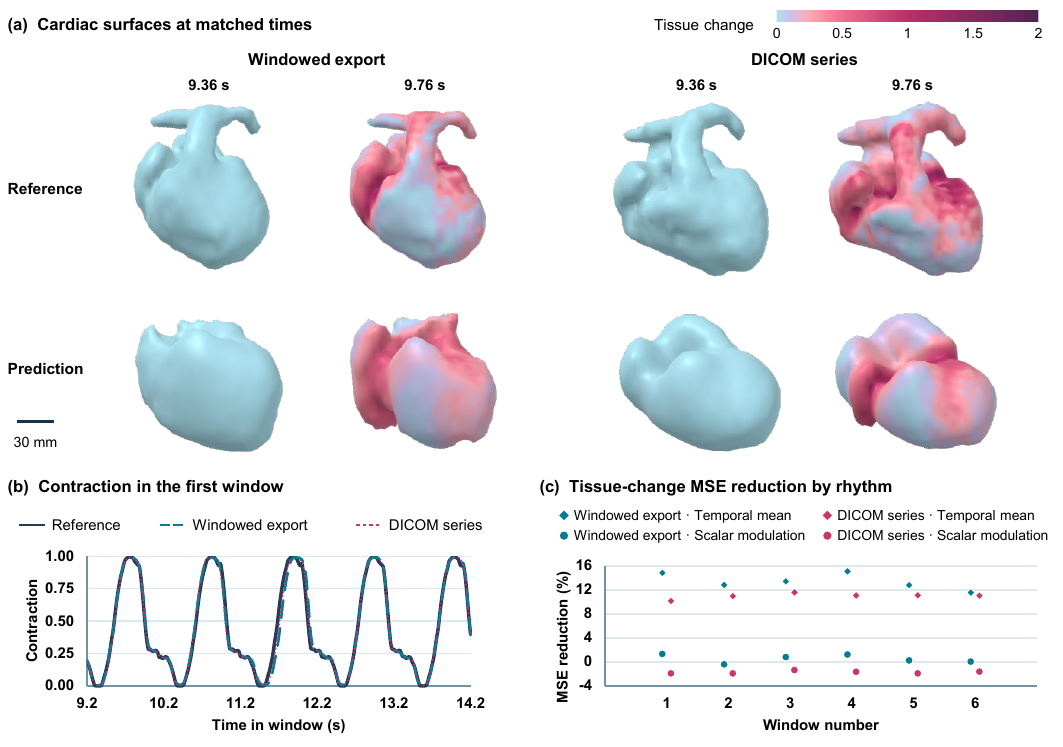}
\caption{Time-resolved imaging in two thoracic models. (a) Reference and predicted surfaces at matched times, colored by tissue change. (b) Reference and estimated contraction in the first window. (c) Tissue-change MSE reduction by rhythm and baseline.}
\label{fig:reconstruction}
\end{figure*}

Representative reconstructions at 9.36 and 9.76\,s in the first window are shown in Fig.~\ref{fig:reconstruction}(a). These instants correspond to minimal and near-maximal contraction, respectively, along the reference trajectory in Fig.~\ref{fig:reconstruction}(b). The surfaces delineate the 50\% whole-heart occupancy isosurface, with color indicating the local magnitude of tissue change. In both models, the reconstructed maps exhibit greater tissue changes near peak contraction, consistent with the corresponding reference maps. The synchronized references allow the timing of contraction and the spatial distribution of tissue changes to~be~\mbox{assessed separately.}

\subsection{Reconstruction Accuracy}\label{sec:accuracy}

To isolate changes caused by cardiac contraction, the reference maps for all frames were generated at the same exhalation level ($e = 0.5$). For each frame, the reference contraction coordinate determined the interpolated fractions of the five cardiac regions. Their sum gives the fraction of each voxel occupied by the heart. Replacing the systolic endpoint in~\eqref{eq:maps} with the current state gives the tissue change since diastole. The surfaces in Fig.~\ref{fig:reconstruction}(a) trace the boundary at 50\% whole-heart occupancy for both models at 9.36 and 9.76\,s in the first window. These times correspond to minimal and near-maximal contraction, respectively, along the reference \mbox{trajectory}~in~Fig.~\ref{fig:reconstruction}(b).

The mean squared error (MSE) for each window was calculated over all voxels and all 1,500 frames. For each scan, each method's MSE was averaged across the six windows before calculating relative reductions. Positive values in Fig.~\ref{fig:reconstruction}(c) indicate lower error with frame-by-frame reconstruction. The first baseline assigned the temporal mean of the predicted maps to every frame in the window. Relative to this baseline, tissue-change MSE fell in all 12 windows, with overall reductions of 13.43\% and 11.00\% for the first and second scans, respectively. The second baseline scaled the predicted change map at peak contraction by each frame's estimated contraction coordinate. Compared with this scalar modulation, MSE fell in five of six windows for the first scan (0.52\% overall) and rose in all six for the second (1.74\% overall). For whole-heart occupancy, MSE rose by 0.35\% in the first scan and fell by 0.92\% in the second relative to the temporal mean. Compared with using the diastolic occupancy map for every frame, MSE fell by 2.66\% and 1.97\%, respectively.

These comparisons illustrate how the synchronized tissue maps support quantitative assessment of both spatial reconstruction and temporal cardiac variations. The mixed results against scalar modulation also indicate that the observed improvements over time-averaged maps do not establish a consistent advantage over alternative dynamic representations. The evaluation is limited to simulated RF observations and two CT-derived thoracic phantoms.
\section{Discussion}\label{sec:discussion}

\looseness=-1 The proposed framework decouples full-wave electromagnetic simulation from the temporal evolution of physiological motion by parameterizing cardiopulmonary dynamics in a low-dimensional state space. For each CT-derived thoracic phantom, electromagnetic responses and tissue fractions computed at 45 discrete states can be reused to generate 9,000 synchronized frames across six physiological rhythms. Interpolation along shared motion coordinates maintains the correspondence between each RF observation and its associated tissue distribution. Consequently, incorporating new physiological rhythms requires only temporal synthesis, whereas changes in anatomy or probe configuration require additional full-wave simulations. This formulation assumes that the anatomical configuration is uniquely determined by the exhalation and contraction coordinates, without explicitly representing motion history. From a dataset perspective, the six windows derived from each CT scan share the same anatomical model and reference maps. Scan-level aggregation is therefore appropriate when assessing intersubject variability. The supplementary sleep challenge further enables comparisons across physiological recording sources while maintaining the same anatomical configurations.

The substantially weaker contraction-induced RF variations require accuracy assessment beyond that of the full electromagnetic response. Under the primary frequency sampling scheme, the median ratio of the cardiac difference norm to the full-response norm was 2.07\%, resulting in greater sensitivity to state-dependent interpolation residuals. Although subtracting the diastolic response at the same exhalation level cancels errors common to both states, the remaining residual may constitute a considerable fraction of the cardiac difference. This explains the difference between the median relative errors of 0.0312\% for the full RF response and 1.77\% for the cardiac difference. The comparison between cubic spline and bilinear interpolation also reveals a tradeoff between typical and upper-tail errors, motivating the consideration of both median and high-percentile errors when selecting an interpolation scheme. These results quantify interpolation accuracy relative to direct numerical solutions rather than agreement with experimentally measured RF signals.

\looseness=-1 The voxelwise representation of regional tissue fractions provides spatial information beyond conventional whole-heart occupancy maps. During ventricular contraction, an increase in myocardial volume fraction may coincide with a decrease in blood volume fraction within the same voxel, even when its total cardiac occupancy remains unchanged. Aggregating cardiac regions before differencing can therefore suppress internal tissue variations. In the example in Fig.~\ref{fig:fractions}(b)--(d), such aggregation canceled 55.58\% of the regional tissue-change magnitude. Summing the absolute regional differences preserves the magnitude of these local variations, providing a complementary spatial reference for evaluating RF cardiac imaging. However, this representation does not directly characterize displacement directions, and its spatial accuracy depends on anatomical delineation and registration. The atlas registration and image export experiments highlight the influence of anatomical modeling on the reliability of the generated references.

The additional CT-based imaging experiments illustrate the potential of the proposed framework for evaluating time-resolved cardiac reconstruction. The synchronized tissue maps enable framewise assessment of cardiac variations that cannot be characterized by static anatomical references alone. Nevertheless, the present framework relies on population-derived motion priors adapted to static CT anatomy, rather than directly measured subject-specific cardiac and respiratory motion. The independently acquired physiological recordings determine temporal variations but do not establish individualized motion amplitudes. Furthermore, the electromagnetic verification and clinical CT experiments remain simulation-based and do not establish in vivo reconstruction accuracy. Future work will focus on acquiring synchronized multichannel RF measurements and dynamic cardiac images, registering these observations to the probe coordinate system, and refining the subject-specific motion and electromagnetic models to enable direct assessment of cardiac motion reconstruction in vivo.
\section{Conclusion}\label{sec:conclusion}

This paper presented PhantomRF-Cardio, a physics-based framework for dynamic cardiac digital phantom modeling and synchronized RF data generation. Cardiac and respiratory motion priors are adapted to CT-derived thoracic models, and full-wave responses and regional tissue fractions at 45 cardiopulmonary states are reused across physiological rhythms through state-space interpolation, avoiding framewise electromagnetic simulations. The framework generated 1,740 primary paired windows from 290 CT scans and 20 supplementary sleep-challenge windows. Median relative interpolation errors were 1.77\% for contraction-induced RF differences and 2.72\% for signed changes in regional tissue fractions. The voxelwise tissue-change representation preserves internal cardiac variations that may be obscured by whole-heart occupancy maps, supporting the development and quantitative evaluation of time-resolved 3-D RF cardiac imaging methods.



\begin{thebibliography}{10}
\providecommand{\url}[1]{#1}
\csname url@samestyle\endcsname
\providecommand{\newblock}{\relax}
\providecommand{\bibinfo}[2]{#2}
\providecommand{\BIBentrySTDinterwordspacing}{\spaceskip=0pt\relax}
\providecommand{\BIBentryALTinterwordstretchfactor}{4}
\providecommand{\BIBentryALTinterwordspacing}{\spaceskip=\fontdimen2\font plus
\BIBentryALTinterwordstretchfactor\fontdimen3\font minus
  \fontdimen4\font\relax}
\providecommand{\BIBforeignlanguage}[2]{{%
\expandafter\ifx\csname l@#1\endcsname\relax
\typeout{** WARNING: IEEEtran.bst: No hyphenation pattern has been}%
\typeout{** loaded for the language `#1'. Using the pattern for}%
\typeout{** the default language instead.}%
\else
\language=\csname l@#1\endcsname
\fi
#2}}
\providecommand{\BIBdecl}{\relax}
\BIBdecl

\bibitem{Hui2018NCS}
\BIBentryALTinterwordspacing
X.~Hui and E.~C. Kan, ``Monitoring vital signs over multiplexed radio by
  near-field coherent sensing,'' \emph{Nat. Electron.}, vol.~1, no.~1, pp.
  74--78, 2018. [Online]. Available:
  \url{https://doi.org/10.1038/s41928-017-0001-0}
\BIBentrySTDinterwordspacing

\bibitem{Sharma2020Wearable}
\BIBentryALTinterwordspacing
P.~Sharma, X.~Hui, J.~Zhou, T.~B. Conroy, and E.~C. Kan, ``Wearable
  radio-frequency sensing of respiratory rate, respiratory volume, and heart
  rate,'' \emph{npj Digit. Med.}, vol.~3, no.~1, Jul. 2020, {Art. no. 98}.
  [Online]. Available: \url{https://doi.org/10.1038/s41746-020-0307-6}
\BIBentrySTDinterwordspacing

\bibitem{Li2024Coupling}
\BIBentryALTinterwordspacing
C.~Li, S.~Zheng, X.~Hui, and X.~Zhang, ``Electromagnetic effective coupling and
  high spatial resolution theory in near-field cardiac sensing,'' \emph{IEEE
  Trans. Microw. Theory Techn.}, vol.~72, no.~4, pp. 2283--2297, Apr. 2024.
  [Online]. Available: \url{https://doi.org/10.1109/TMTT.2023.3346680}
\BIBentrySTDinterwordspacing

\bibitem{Li2024Multipoint}
\BIBentryALTinterwordspacing
C.~Li, S.~Zheng, X.~Zhang, and X.~Hui, ``Electromagnetic model and validation
  of multi-point near-field cardiac sensing system,'' in \emph{Proc. 7th IEEE
  Int. Conf. Electron. Inf. Commun. Technol. (ICEICT)}, Xi'an, China, 2024, pp.
  603--605. [Online]. Available:
  \url{https://doi.org/10.1109/ICEICT61637.2024.10671120}
\BIBentrySTDinterwordspacing

\bibitem{Zhang2024RFCardiac}
B.-B. Zhang \emph{et~al.}, ``Monitoring long-term cardiac activity with
  contactless radio frequency signals,'' \emph{Nat. Commun.}, vol.~15, no.~1,
  Dec. 2024, {Art. no. 10598}.

\bibitem{Lei2024FMCWDataset}
G.~Lei, W.~Cheng, X.~Yin, and Y.~Wu, ``The dataset of multi-target vital signs
  monitored by {FMCW} radar,'' \emph{Data Brief}, vol.~57, Dec. 2024, {Art. no.
  111027}.

\bibitem{Gaikovich2023Thorax}
\BIBentryALTinterwordspacing
K.~P. Gaikovich \emph{et~al.}, ``Microwave near-field dynamical tomography of
  thorax at pulmonary and cardiovascular activity,'' \emph{Diagnostics},
  vol.~13, no.~6, Mar. 2023, {Art. no. 1051}. [Online]. Available:
  \url{https://doi.org/10.3390/diagnostics13061051}
\BIBentrySTDinterwordspacing

\bibitem{Tello1995Thorax}
\BIBentryALTinterwordspacing
R.~Tello, J.~Kruskal, D.~Dupuy, and P.~Costello, ``In vivo three-dimensional
  evaluation of the tracheobronchial tree,'' \emph{J. Thorac. Imaging},
  vol.~10, no.~4, pp. 291--293, 1995. [Online]. Available:
  \url{https://doi.org/10.1097/00005382-199501040-00006}
\BIBentrySTDinterwordspacing

\bibitem{Wasserthal2023}
J.~Wasserthal \emph{et~al.}, ``{TotalSegmentator}: robust segmentation of 104
  anatomic structures in {CT} images,'' \emph{Radiol. Artif. Intell.}, vol.~5,
  no.~5, Sep. 2023, {Art. no. e230024}.

\bibitem{Ackerman1998VHP}
\BIBentryALTinterwordspacing
M.~J. Ackerman, ``The {Visible Human Project}: a resource for anatomical
  visualization,'' \emph{Stud. Health Technol. Inform.}, vol. 52, pt.~2, pp.
  1030--1032, 1998. [Online]. Available:
  \url{https://pubmed.ncbi.nlm.nih.gov/10384616/}
\BIBentrySTDinterwordspacing

\bibitem{Noetscher2017VHP}
\BIBentryALTinterwordspacing
G.~M. Noetscher, A.~T. Htet, N.~D. Maino, and P.~A. Lacroix, ``The {Visible
  Human Project} male {CAD} based computational phantom and its use in
  bioelectromagnetic simulations,'' in \emph{Proc. 39th Annu. Int. Conf. IEEE
  Eng. Med. Biol. Soc. (EMBC)}, Seogwipo, South Korea, 2017, pp. 4227--4230.
  [Online]. Available: \url{https://doi.org/10.1109/EMBC.2017.8037789}
\BIBentrySTDinterwordspacing

\bibitem{Bernard2018ACDC}
O.~Bernard \emph{et~al.}, ``Deep learning techniques for automatic {MRI}
  cardiac multi-structures segmentation and diagnosis: Is the problem solved?''
  \emph{IEEE Trans. Med. Imaging}, vol.~37, no.~11, pp. 2514--2525, Nov. 2018.

\bibitem{Lee2025RadarMRI}
W.~Lee \emph{et~al.}, ``{MRI} retrospective respiratory gating and cardiac
  sensing by {CW Doppler} radar: A feasibility study,'' \emph{IEEE Trans.
  Biomed. Eng.}, vol.~72, no.~1, pp. 112--122, Jan. 2025.

\bibitem{Zhu2025Radar4DCT}
J.~Zhu \emph{et~al.}, ``Retrospective {4D-CT} binning based on concurrent
  non-contact respiratory and cardiac phase tracking using millimeter wave
  ({mmWave}) radar,'' \emph{Med. Phys.}, vol.~52, no.~10, Oct. 2025, {Art. no.
  e18113}.

\bibitem{Segars2010XCAT}
\BIBentryALTinterwordspacing
W.~P. Segars, G.~Sturgeon, S.~Mendonca, J.~Grimes, and B.~M.~W. Tsui, ``{4D
  XCAT} phantom for multimodality imaging research,'' \emph{Med. Phys.},
  vol.~37, no.~9, pp. 4902--4915, Sep. 2010. [Online]. Available:
  \url{https://doi.org/10.1118/1.3480985}
\BIBentrySTDinterwordspacing

\bibitem{Mukherjee2024InSilico}
T.~Mukherjee \emph{et~al.}, ``In-silico heart model phantom to validate cardiac
  strain imaging,'' \emph{Comput. Biol. Med.}, vol. 181, Oct. 2024, {Art. no.
  109065}.

\bibitem{Li2025MCI}
\BIBentryALTinterwordspacing
C.~Li, S.~Zheng, X.~Hui, and X.~Zhang, ``Microwave coincident imaging for
  cardiac morphology reconstruction,'' in \emph{Proc. IEEE MTT-S Int. Wireless
  Symp. (IWS)}, Xi'an, China, 2025, pp. 1--3. [Online]. Available:
  \url{https://doi.org/10.1109/iws65943.2025.11177670}
\BIBentrySTDinterwordspacing

\bibitem{Li2026SAR2Mesh}
\BIBentryALTinterwordspacing
J.~Li, C.~Fu, M.~Zheng, Y.~Liu, X.~Zhuang, and Q.~Chen, ``{Towards 3D heart
  mesh generation using contactless radar imaging and physics-informed neural
  network},'' arXiv:2605.26003v1, preprint, 2026. [Online]. Available:
  \url{https://arxiv.org/abs/2605.26003v1}
\BIBentrySTDinterwordspacing

\bibitem{Vandemeulebroucke2011Motion}
J.~Vandemeulebroucke, S.~Rit, J.~Kybic, P.~Clarysse, and D.~Sarrut,
  ``{Spatiotemporal motion estimation for respiratory-correlated imaging of the
  lungs},'' \emph{Med. Phys.}, vol.~38, no.~1, pp. 166--178, Jan. 2011.

\bibitem{Gabriel1996}
S.~Gabriel, R.~W. Lau, and C.~Gabriel, ``The dielectric properties of
  biological tissues: {III}. {Parametric} models for the dielectric spectrum of
  tissues,'' \emph{Phys. Med. Biol.}, vol.~41, no.~11, pp. 2271--2293, Nov.
  1996.

\bibitem{ITIS2022Tissue}
\BIBentryALTinterwordspacing
{IT'IS Foundation}, ``{Tissue Properties Database V4.1},'' 2022. [Online].
  Available:
  \url{https://itis.swiss/virtual-population/tissue-properties/downloads/database-v4-1/}
\BIBentrySTDinterwordspacing

\bibitem{Yee1966}
K.~S. Yee, ``Numerical solution of initial boundary value problems involving
  {Maxwell}'s equations in isotropic media,'' \emph{IEEE Trans. Antennas
  Propag.}, vol.~14, no.~3, pp. 302--307, May 1966.

\bibitem{Warren2016gprMax}
C.~Warren, A.~Giannopoulos, and I.~Giannakis, ``{gprMax}: Open source software
  to simulate electromagnetic wave propagation for ground penetrating radar,''
  \emph{Comput. Phys. Commun.}, vol. 209, pp. 163--170, Dec. 2016.

\bibitem{TotalDataset}
J.~Wasserthal, ``{Dataset with segmentations of 117 important anatomical
  structures in 1228 CT images},'' Zenodo, ver. 2.0.1, 2023.

\bibitem{CTLITE}
\BIBentryALTinterwordspacing
{YongchengYAO}, ``{TotalSegmentator-CT-Lite},'' Hugging Face, rev. 6f14b84,
  2025. [Online]. Available:
  \url{https://huggingface.co/datasets/YongchengYAO/TotalSegmentator-CT-Lite/tree/6f14b84}
\BIBentrySTDinterwordspacing

\bibitem{MedOtter}
\BIBentryALTinterwordspacing
{MedOtter}, ``{TotalSegmentator Cardiac Dataset},'' Hugging Face, rev. e17ea8e,
  2025. [Online]. Available:
  \url{https://huggingface.co/datasets/MedOtter/totalsegmentator-cardiac/tree/e17ea8e}
\BIBentrySTDinterwordspacing

\bibitem{Fantasia}
\BIBentryALTinterwordspacing
N.~Iyengar, C.-K. Peng, R.~Morin, A.~L. Goldberger, and L.~A. Lipsitz,
  ``{Fantasia Database},'' PhysioNet, ver. 1.0.0, 1994. [Online]. Available:
  \url{https://physionet.org/content/fantasia/1.0.0/}
\BIBentrySTDinterwordspacing

\bibitem{Cebs}
\BIBentryALTinterwordspacing
M.~A. Garc{\'i}a-Gonz{\'a}lez, A.~Argelag{\'o}s-Palau,
  M.~Fern{\'a}ndez-Chimeno, and J.~Ramos-Castro, ``{Combined measurement of
  ECG, Breathing and Seismocardiograms (CEBS database)},'' PhysioNet, ver.
  1.0.0, 2013. [Online]. Available:
  \url{https://physionet.org/content/cebsdb/1.0.0/}
\BIBentrySTDinterwordspacing

\bibitem{Sleep}
\BIBentryALTinterwordspacing
G.~Moody, ``{MIT-BIH Polysomnographic Database},'' PhysioNet, ver. 1.0.0, 1999.
  [Online]. Available: \url{https://physionet.org/content/slpdb/1.0.0/}
\BIBentrySTDinterwordspacing

\bibitem{MaierHein2024Metrics}
L.~Maier-Hein \emph{et~al.}, ``Metrics reloaded: recommendations for image
  analysis validation,'' \emph{Nat. Methods}, vol.~21, no.~2, pp. 195--212,
  Feb. 2024.

\end{thebibliography}
\end{document}